%% file: 00_main.tex
\documentclass[10pt, conference, letterpaper]{IEEEtran}

\usepackage{cite}
\usepackage{amsmath,amssymb,amsfonts}
\usepackage{graphicx}
\usepackage{textcomp}
\usepackage{xcolor}

\usepackage{url}
\usepackage{subfigure}
\usepackage{booktabs}
\usepackage{multirow}
\usepackage{balance}
\usepackage{listings}
\usepackage{booktabs}
\usepackage{pifont}
\usepackage{enumitem}
\usepackage{siunitx}
\usepackage[inkscapelatex=false]{svg}
\usepackage{bm}
\usepackage{array}
\usepackage{ragged2e}
\usepackage{tabularray}
\usepackage[normalem]{ulem}
\usepackage{enumitem}
\usepackage{xspace}
\usepackage{subcaption}
\usepackage[ruled,vlined,linesnumbered]{algorithm2e}

\usepackage{caption}
\newcommand{\ie}{\textit{i}.\textit{e}.}
\newcommand{\eg}{\textit{e}.\textit{g}.}

\newcommand{\projectName}{RIO\xspace}

\def\BibTeX{{\rm B\kern-.05em{\sc i\kern-.025em b}\kern-.08em
    T\kern-.1667em\lower.7ex\hbox{E}\kern-.125emX}}
\begin{document}

\title{RIO: Towards Harmonious xApp Coexistence via Runtime Intelligence Orchestration}


\author{
    \IEEEauthorblockN{Jianing Zhang\IEEEauthorrefmark{2}, Shiming Yu\IEEEauthorrefmark{2}, Kaiyan Cui\IEEEauthorrefmark{3}, Yuanqing Zheng\IEEEauthorrefmark{2}}
    \IEEEauthorblockA{\IEEEauthorrefmark{2}The Hong Kong Polytechnic University,
    \IEEEauthorrefmark{3}Nanjing University of Posts and Telecommunications}
}

\maketitle

\begin{abstract}
Open Radio Access Network (O-RAN) enables AI-native cellular control by introducing diverse AI-driven xApps. 
Serving heterogeneous xApps on shared computing system, however, introduces a fundamental coexistence challenge: the system must guarantee stringent, diverse latency deadlines while optimizing task performance under dynamic resource contention.
Existing orchestrators rely on static offline profiling and policies, leaving them highly vulnerable to runtime execution dynamics in operational RAN environments.
This paper presents \projectName, a runtime-aware orchestration framework for harmonious xApp coexistence. 
\projectName maintains a multi-scale pool of pre-trained model variants for each AI task and continuously tracks execution latencies and system utilization online.
Upon detecting sustained resource contention or under-utilization, \projectName automatically selects suitable model variants on the fly, enabling orchestration policies to continuously adapt to time-varying operational conditions.
Extensive evaluations on a realistic 5G O-RAN testbed demonstrate that \projectName cuts the aggregate latency violation ratio from \SI{85.6}{\percent} to \SI{3.3}{\percent} and reduces the average tail excess latency from \SI{81.9}{\percent} to \SI{5.1}{\percent}, while preserving task performance with negligible orchestration overhead.
\end{abstract}


\input{01_introduction}
\input{02_background}
\input{03_system_design}

\input{04_evaluation}
\input{06_related_work}
\input{07_conclusion}


\clearpage
\balance
\bibliographystyle{IEEEtran}
\input{output.bbl}

\end{document}

%% file: 01_introduction.tex
\section{Introduction}

Open Radio Access Network (O-RAN) \cite{ORANAlliance} has emerged as a new paradigm for the telecom ecosystem beyond 5G. 
It is transforming mobile infrastructure by decomposing traditional, vendor-locked base stations into a disaggregated, software-defined ecosystem. 
By standardizing open interfaces among the Central Unit (CU), Distributed Unit (DU), and Radio Unit (RU), O‑RAN decouples hardware from software functions, enabling a modular, interoperable architecture for multi-vendor deployment. 
At the core of O-RAN is the introduction of RAN Intelligent Controller (RIC), which introduces an open control plane with programmable applications (\ie, xApps). 
RIC aligns naturally with the broader momentum of the AI revolution, motivating the telecom industry to see AI as a compelling solution for complex RAN problems \cite{ananthanarayanan2025distributed} and driving towards AI‑native cellular networks \cite{khan2023ai,AIRANAlliance,yu2026ranpilot}.


This new architecture has accelerated the deployment of AI applications for intelligent network optimization, such as resource allocation \cite{ko2024edgeric,balasingam2024application,singh2021energy,fiandrino2023explora}, traffic steering \cite{lacava2023programmable,ntassah2023xapp,ye2024dissecting,foukas2017orion}, and interference mitigation \cite{sun2024spotlight,kilinc2022jade}.
The coexistence of these diverse xApps, however, expose a fundamental challenge:
they must contend for finite compute resources while satisfying heterogeneous performance and latency targets. 
Since these xApps contend in the time-sensitive RAN control loop, missing a task-specific deadline renders the resulting control action stale or outright invalid. For instance, a delayed load balancing decision may leave a congested cell overloaded well past the critical window, ultimately prolonging packet delay violations for the affected slice \cite{etsi104226}.
Existing xApp orchestrators \cite{d2022orchestran,mungari2024oreo} measure the latency, task performance, and resource consumption of each xApp and make one-shot optimal orchestration decisions before deployment.
They model each xApp as a static service with pre‑profiled characteristics, assuming these features remain valid after deployment.
However, measurements from our live 5G O‑RAN testbed reveal that xApp runtime latency is highly dynamic over time, and varies 
with resource contention (Fig.~\ref{fig:runtime_contention}). 
As such, current static profiling and one‑shot orchestration are ill-suited for real operational dynamics.

Rather than letting static orchestration fail under operational dynamics, we explore a new orchestration method, which is runtime-aware and continuously adaptive.
Translating this basic idea into a practical system turns out challenging and entails two fundamental problems:
(1) \textit{Runtime performance modeling}: Accurately capturing xApp performance on the fly is non-trivial due to its sensitivity to multidimensional factors.
Beyond finite hardware resources (\eg, shared GPUs or memory), performance characteristics are tightly coupled to contentions among coexisting xApps and fluctuating KPM traffic volumes. 
(2) \textit{Continuous orchestration evolution}: Due to the inherent volatility of O-RAN traffic, an orchestration policy that optimally mitigates contention during a surge can quickly become severely suboptimal. 
The orchestrator must continuously evolve its strategies to match these network variations without introducing prohibitive latency.

To address these challenges, we present \projectName, the first runtime intelligence orchestration framework for harmonious xApp coexistence in O-RAN. \projectName consists of three key components:
(1) A \textit{model manager} that manages multiple variants for each AI/ML-based xApp, enabling controllable trade-offs among task performance, inference latency, and resource consumption. These variants provide the basic scaling options for runtime orchestration.
(2) A \textit{runtime monitor} that accurately characterizes xApp behavior dynamics and cross-xApp contention. It safely profiles execution metrics without interfering with live RAN operations, and triggers orchestration when necessary.
(3) An \textit{RL-based orchestration agent} that leverages these runtime xApp profiles to drive deployment decisions. By interacting with the observed runtime states, the agent selects suitable model variants for coexisting xApps, allowing \projectName to respond to varying operational dynamics while balancing latency compliance and task performance.

Our evaluations on a live 5G O-RAN testbed \cite{srsRAN} demonstrate that \projectName effectively orchestrates xApps under runtime operational dynamics, reducing latency violations to \SI{3.3}{\percent}, compared with \SI{85.6}{\percent} for static orchestration baselines.
In summary, this paper makes the following contributions.
\begin{itemize}[leftmargin = 0.3cm]
\setlength{\itemsep}{2pt}
    \item For the first time, we draw attention to the problem of runtime dynamics in xApp orchestration, identifying its unique challenges and implications.
    \item We propose \projectName, a novel runtime intelligence orchestration framework for harmonious xApp coexistence. \projectName shifts the paradigm from rigid, static management to runtime-aware adaptation.  
    \item We prototype \projectName on a realistic O-RAN testbed with six representative xApps. Results indicate that \projectName significantly reduces the aggregated latency violation ratio while maintaining negligible overhead.
\end{itemize}

%% file: 02_background.tex
\section{Background and Motivation}
\label{sec:background_and_motivation}

\subsection{A Primer on O-RAN}

\begin{figure}[t]
\setlength{\abovecaptionskip}{3pt}
    \centering
    \includegraphics[width=\columnwidth]{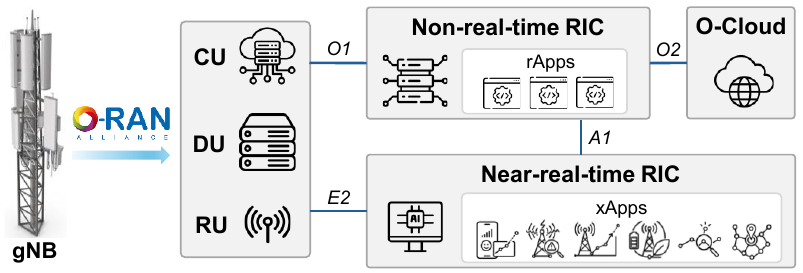}
    \caption{Architecture of Open RAN.}
    \label{fig:OranArchitecture}
    \vspace{-5pt}
\end{figure}

O-RAN evolves cellular infrastructure for 5G and beyond by introducing disaggregation, open interfaces, and intelligent closed-loop control. As illustrated in Fig.~\ref{fig:OranArchitecture}, the traditional RAN is disaggregated into three entities: the O-Radio Unit (O-RU), the O-Distributed Unit (O-DU), and the O-Central Unit (O-CU). Furthermore, RAN Intelligent Controllers (RICs) introduce programmable control across varying timescales. The Non-Real-Time RIC (non-RT RIC), typically embedded within the Service Management and Orchestration (SMO) framework, manages long-term optimization and policy guidance at timescales exceeding \SI{1}{s}. The Near-Real-Time RIC executes fine-grained control loop (\SI{10}{ms}$\sim$\SI{1}{s}) by hosting third-party xApps. These xApps subscribe to Key Performance Measurements (KPMs) via E2 interface to monitor and optimize network state. Together, this modular architecture shifts the RAN from a closed, hardware-centric paradigm to an open, software-defined, and AI-driven platform.

\subsection{xApp development and management}

xApps are modular applications with custom logic, hosted by the near-RT RIC, for monitoring, inference, and control. Through the E2 interface, an xApp collects RAN Key Performance Metrics (KPMs), processes them using application-specific logic, and sends control decisions back to the RAN. This programmable workflow enables AI/ML models to be incorporated into closed-loop RAN control functions.

\begin{figure}[t]
\setlength{\abovecaptionskip}{3pt}
    \centering
    \includegraphics[width=\columnwidth]{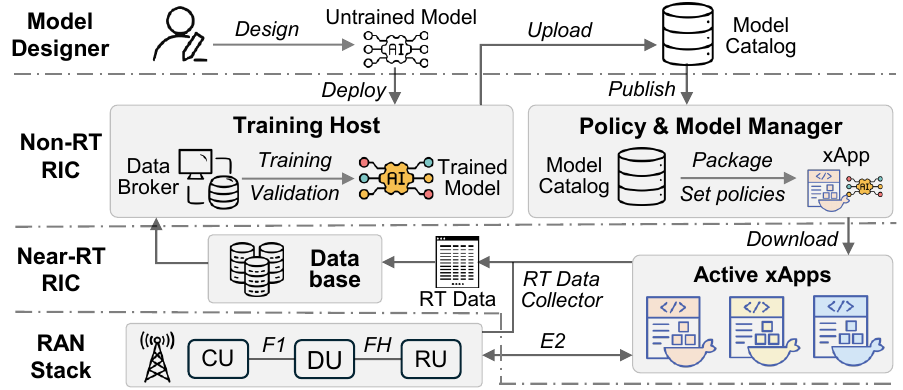}
    \caption{xApp development and management in O-RAN.}
    \label{fig:workflow_orig}
    \vspace{-5pt}
\end{figure}

Fig.~\ref{fig:workflow_orig} illustrates the typical development and management workflow of AI/ML-based xApps. RAN data are collected and used by the training host to train the AI/ML model. The trained model is then returned to the model designer for evaluation and, once approved, published to the model catalog. The approved model is subsequently integrated with the corresponding application logic and packaged as an xApp. The Non-RT RIC may also configure policies that guide its operation, after which the xApp is deployed to the Near-RT RIC for service provision.·

Several open-source platforms support xApp development, deployment, and lifecycle management. The O-RAN Software Community (OSC) provides a cloud-native platform with common RIC services, while FlexRIC offers a lightweight framework for rapid xApp development and experimentation. These platforms connect through the E2 interface to RAN stacks such as srsRAN~\cite{srsRAN} and OAI~\cite{OAI}, forming practical environments for xApp deployment and evaluation. Near-RT RIC services and xApps run as containerized workloads on shared Kubernetes infrastructure~\cite{OSCRIC}. Consequently, co-located xApps share the underlying computing resources and may contend with one another during concurrent execution.



\begin{figure*}[t]
    \setlength{\subfigcapskip}{-4pt}
    \centering
    \subfigure[xApp latency vs. coexistence resource contention]{
        \begin{minipage}[t]{0.8\textwidth}
        \centerline{\includegraphics[height = 2.55cm]{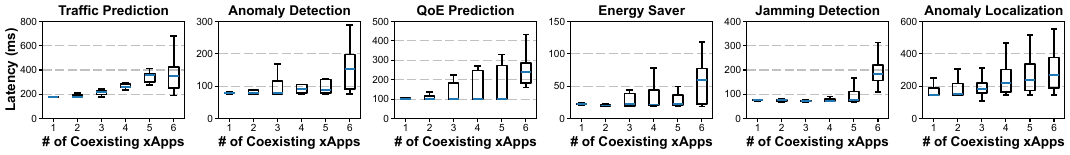}}
        \end{minipage}
    }
    \vspace{-2pt}
    \setlength{\subfigcapskip}{-4pt}
    \centering
    \subfigure[xApp latency vs. query load]{
        \begin{minipage}[t]{0.8\textwidth}
        \centerline{\includegraphics[height = 2.55cm]{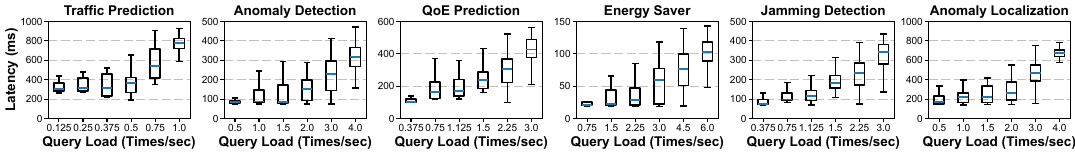}}
        \end{minipage}
    }
    \vspace{-4pt}
    \caption{xApp runtime dynamics under different (a) coexistence resource contention; and (b) query load.}
    \vspace{-5pt}
    \label{fig:runtime_contention}
    \vspace{-3mm}
\end{figure*}

\subsection{Demystifying xApp runtime dynamics}

To understand the runtime dynamics of xApp in RAN operations, we conduct measurement studies on our real-world testbed (\S\ref{sec:implementation}) to evaluate the latency of six representative AI-driven xApps under various operational conditions.

As shown in Fig.~\ref{fig:runtime_contention}(a), scaling the number of co-located xApps from 1 to 6 triggers severe contention, resulting in a nonlinear degradation in latency performance. 
While a standalone application like Traffic Prediction maintains a tightly bounded profile around \SI{180}{ms}, introducing co-existing xApps causes pronounced distribution shift and tail elongation. For instance, the median latency of Jamming Detection more than doubles, while complex workloads like Anomaly Detection and QoE Prediction exhibit massive variance, pushing their maximum tail latencies well past \SI{300}{ms} and \SI{400}{ms}, respectively.
Beyond coexistence density, temporal fluctuations in AI workload introduce another runtime volatility driven by query load. Fig.~\ref{fig:runtime_contention}(b) shows the xApp latency under different query loads. As the query load intensifies, the latency distributions exhibit sharp, threshold-driven inflation. Energy Saver and Traffic Prediction, for example, maintain highly stable profiles under light loads but experience severe increases in tail latency once the query load crosses critical tipping points.

\subsection{Motivation}

The runtime dynamics of xApps fundamentally challenge the static service models and one-shot orchestration strategies, calling for a novel solution. We argue that the xApp orchestration frameworks must track these dynamics to prevent deadline violations and stale control decisions. This motivates us to explore a runtime-aware approach for xApp orchestration.


%% file: 03_system_design.tex
\section{\projectName Design}

\subsection{System Overview}
\label{sec: system_overview}

\begin{figure}[t]
\setlength{\abovecaptionskip}{3pt}
    \centering
    \includegraphics[width =\columnwidth]{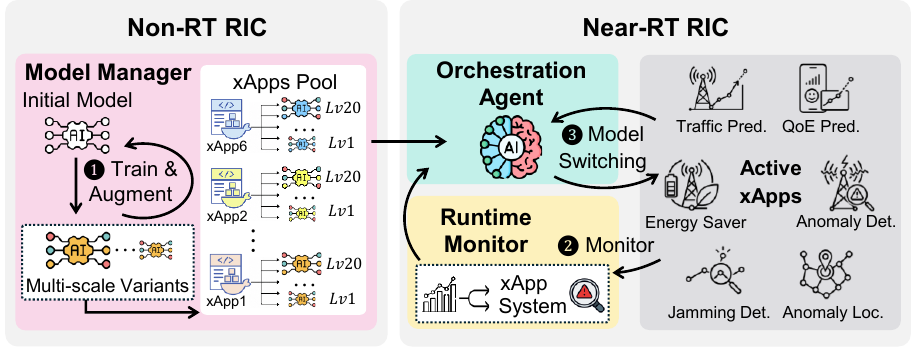}
    \caption{System overview of \projectName.}
    \label{fig:workflow_RIO}
\end{figure}



To address the xApp runtime dynamics in RAN operations, we propose \projectName, a novel runtime intelligence orchestration framework that dynamically profiles xApp execution features and continuously adapts the orchestration strategies for harmonious xApp coexistence. 
As illustrated in Fig.~\ref{fig:workflow_RIO}, \projectName adopts a closed-loop design with three core modules: 
(1) The \textit{model manager} maintains a pool of pre-trained model variants for each xApp. 
While these variants share identical architectures and core functionalities, they offer controllable trade-offs between task performance and computational overhead. 
To ensure rapid runtime responses, model variants are trained and profiled offline; runtime orchestration is then reduced to lightweight switching among these pre-built variants without requiring online retraining.
(2) The \textit{runtime monitor} continuously tracks lightweight system-wide and application-level metrics, including network status, xApp configuration, recent latency statistics, and resource utilization.
By profiling execution metrics safely without disturbing live RAN workflows, it triggers re-orchestration whenever sustained resource contention or under-utilization is detected.
(3) The \textit{orchestration agent} evaluates how model-scaling actions impact runtime latency under dynamic traffic and cross-xApp resource contention. When alerted by the runtime monitor, the agent switches the model variants to enable orchestration optimization. 
Together, this continuous monitoring and model scaling cycle enables an autonomous, closed-loop orchestration.

\subsection{Problem Formulation}
\label{sec:problem_formulation}

We consider a Near-RT RIC hosting $N$ concurrent AI/ML-based xApps.
To balance inference performance against computational footprints, each xApp $x_i$ ($i \in \{1, \dots, N\}$) is equipped with a set of $K_i$ pre-profiled model variants $\mathcal{V}_i = \{v_i^1, v_i^2, \dots, v_i^{K_i}\}$.
These variants offer distinct trade-offs along the latency and performance: larger variants yield higher task accuracy at the cost of elevated execution latency and memory overhead.
At runtime step $t$, the status of the active variant $\tilde{v}_i(t)$ for xApp $x_i$ is characterized as:
\begin{equation}
\label{eq:runtime_status}
\tilde{v}_i(t)=\big(\tilde{\mathcal{L}}_i(t), \tilde{p}_i(t), \tilde{m}_i(t)\big)
\end{equation}
where $\tilde{\mathcal{L}}_i(t)$ represents the empirical runtime latency distribution captured across a recent observation window, while $\tilde{p}_i(t) \in (0, 1]$ and $\tilde{m}_i(t)$ denote the normalized task performance and GPU memory footprint of the active variant, respectively. Unlike static orchestration baselines \cite{mungari2024oreo,d2022orchestran} that rely on offline profiling, \projectName tracks $\tilde{\mathcal{L}}_i(t)$ online to capture dynamic resource contention and fluctuating query loads.

We model the runtime intelligence orchestration as a sequential state transition process.
Let $\tilde{\mathbf{v}}(t) = (\tilde{v}_1(t), \dots, \tilde{v}_N(t))$ denote the model variant deployment state across all $N$ active xApps at step $t$. 
Upon detecting sustained resource contention or under-utilization, \projectName executes an orchestration action $a_t$ to switch the active variants, shifting the system to a new state $\tilde{\mathbf{v}}(t+1)$. Each variant is selected from the candidate set $\mathcal{V}_i$, and the resulting orchestration must be feasible under the available resource budget. After each orchestration action, \projectName measures the updated runtime state before making the next orchestration decision.

To guide the orchestration actions, we formulate an objective function that balances latency compliance $L_t$, task performance $P_t$, and model-switching overhead $S_t$:  

\noindent\textbf{Latency violation:} For each xApp $x_i$ with deadline $d_i$, let $\tilde{\mathcal{L}}_i^+(t) \subseteq \tilde{\mathcal{L}}_i(t)$ be the subset of latency samples exceeding $d_i$. We quantify the violation frequency $r_i(t)$ and average tail severity $e_i(t)$ as:
\begin{equation}
r_i(t)=\frac{|\tilde{\mathcal{L}}_i^+(t)|}{|\tilde{\mathcal{L}}_i(t)|},
\qquad
e_i(t)=
\mathbb{E}_{\tau\in\tilde{\mathcal{L}}_i^+(t)}
\left[\frac{\tau-d_i}{d_i}\right]
\end{equation}
The total latency penalty combines these metrics via xApp-specific sensitivity weights $\alpha_i$ and $\beta_i$:
\begin{equation}
\label{eq:latency}
L_t=\sum_{i=1}^{N}\left(\alpha_i r_i(t)+\beta_i e_i(t)\right),
\end{equation}

\noindent\textbf{Task performance:} Let $p_i^{\max}$ denote the task performance of xApp $x_i$'s largest candidate variant. The aggregate performance loss is weighted by $\gamma_i$:
\begin{equation}
\label{eq:performance}
P_t=\sum_{i=1}^{N}\gamma_i\big(p_i^{max}-\tilde{p}_i(t)\big),
\end{equation}

\noindent\textbf{Switching overhead:} To prevent runtime oscillations and transient execution stalls during model swapping, we penalize active switching via a model-switching cost $C(a_t)$:
\begin{equation}
\label{eq:switch}
S_t=C(a_t),
\end{equation}

The objective of runtime orchestration over $T$ decision steps is to minimize the final post-orchestration penalties alongside the cumulative orchestration action overhead, subject to hard hardware resource constraints:
\begin{equation}
\label{eq:orchestration_problem}
\begin{aligned}
\min_{\{a_t\}_{t=0}^{T-1}} \quad 
& L_T + P_T + \rho \sum_{t=0}^{T-1} C(a_t) \\
\text{s.t.} \quad
& \sum_{i=1}^{N}\tilde{m}_i(t)\leq M, \quad t=0,\ldots,T .
\end{aligned}
\end{equation}

\subsection{Model Manager}
\label{subsec:model_manager}

Rather than altering the internal application logic or triggering expensive online model retraining, \projectName manages the computational footprint of active xApps by dynamically switching among a set of pre-trained model variants. For each xApp $x_i$, \projectName prepares a multi-scale variant space $\mathcal{V}_i$. At runtime, when the Near-RT RIC experiences resource pressure or workload shifts, the orchestrator adjusts the active variant state $\tilde{v}_i(t)$ without interrupting live control loops or incurring runtime training overhead.

\subsubsection{Model Variant Space}
All variants within a given xApp share identical functions and backbone network architectures but differ in computational complexity, controlled by key structural hyperparameters. For example, the QoE prediction xApp employs an LSTM-based architecture; its variant space is constructed by systematically scaling the input sequence length, hidden state dimension, and recurrent layer depth. These architectural parameters are selected to span a wide range of execution latencies and predictive accuracy, establishing explicit offline trade-offs for runtime orchestration. In our implementation, each xApp is provisioned with $K_i = 20$ variants to ensure fine-grained scaling choices.

\subsubsection{Offline Profiling and Metrics}
Each model variant is trained on real-world RAN data traces collected from our testbed (\S\ref{sec:implementation}). We profile each variant $v_i^k \in \mathcal{V}_i$ in isolation to extract its static properties: static inference latency, memory footprint $\tilde{m}_i^k$, and normalized task performance score $p_i^k \in (0, 1]$. 
The metric for $p_i^k$ reflects each xApp's application-specific objective. For example, in the QoE prediction, performance is evaluated using the Normalized Root Mean Square Error (NRMSE) on a validation set. To align with the task performance formulation (\S\ref{sec:problem_formulation}), we map validation error to a normalized score:
\begin{equation}
p_i^k = \min\left(1,\, \frac{e_i^{K_i}}{e_i^k}\right)
\end{equation}
where $e_i^k$ is the NRMSE of variant $v_i^k$, and $e_i^{K_i}$ represents the NRMSE of the largest, highest-capacity model variant. Under this formulation, $p_i^k \in (0, 1]$, where higher scores denote better task performance.  

\subsubsection{Model Variant Augmentation}

\begin{figure}[t]
\setlength{\abovecaptionskip}{3pt}
    \centering
    \includegraphics[width=\columnwidth]{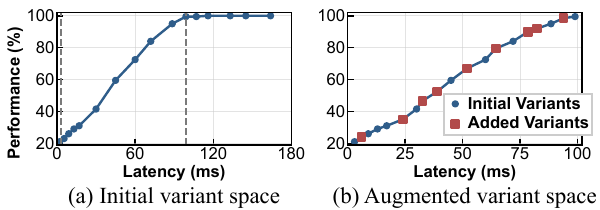}
    \caption{Latency-performance profiles of the QoE prediction xApp:
    (a) uniformly sampled model variant space; and (b) model variant space after augmentation.}
    \label{fig:VariantsPreparation}
    \vspace{-5pt}
\end{figure}

Constructing a variant space via uniform hyperparameter sampling may result in suboptimal granularity. As shown in Fig.~\ref{fig:VariantsPreparation}(a), the empirical latency-performance of the uniformly sampled QoE prediction variant space exhibits a characteristic S-shaped curve. Near the knee region, small variations in model size produce sharp changes in task performance, whereas regions near the extrema yield diminishing returns. To optimize orchestration granularity, we augment the variant set by densely allocating candidate variants around the critical knee region while sparsely sampling saturated regions. As illustrated in Fig.~\ref{fig:VariantsPreparation}(b), this knee-centric augmentation increases the granularity of the action space in sensitivity-critical operating regions while maintaining a compact candidate set size ($K_i = 20$).

\subsection{Runtime Monitor}
\label{sec:runtime_monitor}

The runtime monitor operates within the Near-RT RIC to continuously profile system performance and xApp execution dynamics. It measures a multi-dimensional state representation to trigger and guide adaptive orchestration.

\subsubsection{State Vector Encoding}
Specifically, the monitored telemetry spans three dimensions: xApp model state, xApp latency profile, and system resource utilization.

\noindent\textbf{xApp model state.} For each active xApp $x_i$, the monitor tracks its runtime workload and deployment state:
\begin{equation}
\mathbf{z}^{\mathrm{model}}_i(t)
=
\big[f_i(t), \tilde{p}_i(t), \tilde{m}_i(t)\big],
\end{equation}
where $f_i(t)$ represents the query load of $x_i$, $\tilde{p}_i(t)$ and $\tilde{m}_i(t)$ denote the task performance score and GPU memory footprint of the currently deployed model variant $\tilde{v}_i(t)$, respectively.

\noindent\textbf{xApp latency profile.} Rather than relying on instantaneous latency spikes, the monitor captures execution dynamics over a sliding observation window $\tilde{\mathcal{L}}_i(t)$. It extracts the violation ratio $r_i(t)$ and average tail excess $e_i(t)$ (see \S\ref{sec:problem_formulation}) alongside a percentile-based tail latency vector $l_i^{\text{tail}}(t)$:
\begin{equation}
\label{eq:state_latency}
\mathbf{z}^{\mathrm{lat}}_i(t) = \big[r_i(t), e_i(t), \boldsymbol{\ell}^{\mathrm{tail}}_i(t)\big]
\end{equation}
To evaluate candidate tail latency vector encodings, we benchmark multiple percentile combinations.
Empirically, we find that a three-percentile vector, capturing the 75th, 90th, and 95th percentiles, strikes an optimal balance between distributional fidelity and simplicity of vector dimension.
\begin{equation}
\label{eq:latency_tail}
\boldsymbol{\ell}^{\mathrm{tail}}_i(t)
=
\big[\ell_i^{75}(t), \ell_i^{90}(t), \ell_i^{95}(t)\big]
\end{equation}

\begin{figure}[t]
\setlength{\abovecaptionskip}{3pt}
    \centering
    \includegraphics[width=\columnwidth]{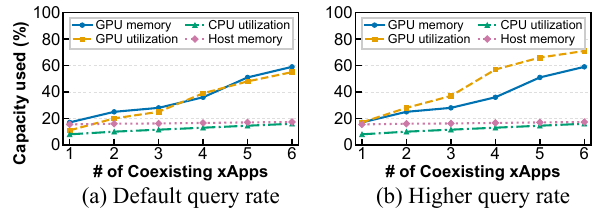}
    \caption{System resource usage with increasing numbers of coexisting xApps under 
    (a) the default query rate and (b) $1.5\times$ the default query rate.}
    \label{fig:system_profiling}
    \vspace{-5pt}
\end{figure}

\noindent\textbf{System resource utilization.}
To measure system-level compute bottlenecks, the monitor tracks aggregate hardware utilization:
\begin{equation}
\mathbf{z}^{\mathrm{sys}}(t)
=
\big[u^{\mathrm{gpu}}(t), m^{\mathrm{gpu}}(t)\big]
\end{equation}
where $u^{\text{gpu}}(t)$ represents recent GPU compute utilization and $m^{\text{gpu}}(t)$ denotes total GPU memory usage. Empirical evaluation across candidate hardware metrics (Fig.~\ref{fig:system_profiling}) indicates that GPU compute and memory footprints provide the most sensitive early indicators of cross-xApp contention in our platform.

The complete state vector $s_t$ is formed by concatenating per-xApp context vectors across all $N$ active xApps with the global hardware status:
\begin{equation}
s_t = \Big[ \big( z_1^{\text{model}}(t), \dots, z_N^{\text{model}}(t) \big),\, \big( z_1^{\text{lat}}(t), \dots, z_N^{\text{lat}}(t) \big),\, z^{\text{sys}}(t) \Big]
\end{equation}

\subsubsection{Orchestration Trigger Mechanism}

To collect these metrics without modifying standard RAN stacks, we implement custom hooks within the srsRAN framework. \projectName evaluates the aggregate latency cost $L_t$ (Eq.~\ref{eq:latency}) as the primary trigger metric for contention detection. 
To prevent transient latency spikes or momentary idle periods from triggering unstable, oscillatory re-orchestration, the monitor employs consecutive observation windows before executing orchestration:
\begin{itemize}[leftmargin = 0.3cm]
    \item \textbf{Contention recovery:} Triggered when $L_t$ exceeds a pre-defined threshold $L_{\text{th}}$ across consecutive observation windows, indicating sustained resource degradation. 
    \item \textbf{Idle recovery:} Triggered when GPU utilization $u^{\text{gpu}}(t)$ remains below $u_{\text{low}}$ across consecutive windows, indicating opportunities to scale up model variants for enhanced task performance.  
\end{itemize}
Once either condition is satisfied, the monitor freezes state $s_t$ and invokes an orchestration action. 

\subsection{Orchestration Agent}

Predicting xApp runtime latency under dynamic operational conditions is inherently challenging: coexisting xApps share finite hardware resources, leading to nonlinear cross-xApp resource contention in which scaling one active variant alters execution latencies across all neighboring workloads. Fixed heuristics based on static, isolated profiles fail in the presence of such mutual interference. Conversely, online exhaustive exploration is prohibitive, as repeated model switching introduces transient execution stalls and prolongs the contention recovery period. To address these challenges, \projectName employs a Deep Reinforcement Learning (DRL) agent for orchestration decisions. By learning action-value dynamics directly from observed state transitions, the agent selects state-aware, multi-app reconfiguration decisions without online trial-and-error.  

\subsubsection{RL agent design}
Generally, the RL-based orchestration agent includes action space, value function network, and reward design.


\noindent\textbf{Action space.}
To ensure predictable, step-wise adaptation, each basic action $a_t$ corresponds to a one-level up-scaling or down-scaling operation applied to a single selected xApp. The action space is discrete and finite. To guarantee system stability during execution, invalid actions (\eg, out-of-bounds scaling or actions exceeding the global GPU memory budget $M$) are dynamically masked prior to policy inference.  

\noindent\textbf{Value function Network.}
Given the discrete action space, we adopt a Double Deep Q-Network (Double DQN)\cite{van2016deep} architecture as the agent backbone. Double DQN decouples greedy action selection from target Q-value evaluation, mitigating the severe Q-value overestimation bias in standard DQN when navigating noisy system environments. Under state $s_t$, the policy selects the feasible action maximizing expected return:
\begin{equation}
\label{eq:action}
a_t=\arg\max_{a\in\mathcal{A}(s_t;M)} Q_{\theta}(s_t,a),
\end{equation}
where $\mathcal{A}(s_t; M)$ represents the set of memory-feasible scaling operations under state $s_t$.

\noindent\textbf{Reward design.}
Aligned with the primary optimization objective in Eq.~\ref{eq:orchestration_problem}, the immediate reward $R_t$ evaluates post-action penalty reductions against reconfiguration costs:
\begin{equation}
\label{eq:reward}
R_t
=
(L_t+P_t)-(L_{t+1}+P_{t+1})-\rho C(a_t).
\end{equation}
where $L_t$ and $P_t$ are the aggregate latency and performance penalties at step $t$, and $C(a_t)$ penalizes switching overhead. This reward strictly incentivizes variant scaling only when the reduction in combined operational penalties outweighs the switching penalty, aligning step-wise reward maximization with action-level cost minimization.

\begin{algorithm}[t]
\small
\caption{RIO Runtime Orchestration}
\label{algorithm:rl_orchestration}
\KwIn{Trained policy $Q_{\theta}$, GPU memory budget $M$,
latency thresholds $L_{\mathrm{th}}$, and GPU
under-utilization threshold $u_{\mathrm{low}}$}
\KwOut{Updated active xApp variant configuration $\tilde{\mathbf{v}}$}
$(s_t,L_t,u_t^{\mathrm{gpu}})
    \gets \textsc{Monitor}()$\;
\While{
    $L_t > L_{\mathrm{th}}$
    \textbf{or}
    $u_t^{\mathrm{gpu}} < u_{\mathrm{low}}$ persists
    }
    {
    $\mathcal{A}_t \gets \mathcal{A}(s_t;M)$\;

    \If{$\mathcal{A}_t=\varnothing$}{
        \textbf{break}\;
    }
    $a_t=(v_i,\Delta)
        \gets
        \displaystyle\arg\max_{a\in\mathcal{A}_t}
        Q_{\theta}(s_t,a),
        \ \Delta\in\{-1,+1\}$\;
    \If{$Q_\theta(s_t,a_t)\leq 0$}{
        \textbf{break}\;
    }
    Apply $a_t$:
    $\tilde{v}_i \gets v_i^{k+\Delta}$\;
    $(s_{t+1},\mathbf{L}_{t+1},u_{t+1}^{\mathrm{gpu}})
        \gets \textsc{Monitor}()$\;
    }
\end{algorithm}

\subsubsection{Offline Policy Learning \& Runtime Inference}
To eliminate online learning overhead and safeguard operational xApps from unstable exploration, \projectName trains the Double DQN policy entirely offline.  
We collect 100 groups of state transitions under different xApp model states, query loads, and runtime contention profiles. 
Each transition is constructed by applying a one-level variant-scaling action to a recorded runtime state and measuring the resulting state and reward. We represent the offline training set as
\begin{equation}
\mathcal{D}
=
\left\{
\left(s_t^{(n)}, a_t^{(n)}, R_t^{(n)}, s_{t+1}^{(n)}\right)
\right\}_{n=1}^{|\mathcal{D}|},
\end{equation}
where $n$ indexes the collected transitions. 
The reward is computed according to Eq.~\eqref{eq:reward}.
During training, $Q_{\theta}$ denotes the online policy network, and $Q_{\bar{\theta}}$ denotes its target copy used only for target-value evaluation. For each sampled transition, the greedy next action is selected by applying the policy rule in Eq.~\eqref{eq:action} to the next state $s_{t+1}$.
The online network $Q_\theta$ is updated by minimizing the Temporal-Difference loss:
\begin{equation}
\mathcal{J}(\theta)
=
\mathbb{E}_{(s_t, a_t, R_t, s_{t+1}) \sim \mathcal{D}} \left[ \left( y_t - Q_\theta(s_t, a_t) \right)^2 \right]
\end{equation}
with the Double DQN target $y_t$ defined as:
\begin{equation}
y_t
=
R_t + \eta \, Q_{\bar{\theta}}\left( s_{t+1},\, \arg\max_{a \in \mathcal{A}(s_{t+1}; M)} Q_\theta(s_{t+1}, a) \right)
\end{equation}
where $\eta$ is the discount factor. The target network $Q_{\bar{\theta}}$ is periodically updated from $Q_{\theta}$ via soft updates.

At runtime, only the lightweight evaluation network $Q_\theta$ is loaded into the Near-RT RIC. Alg.~\ref{algorithm:rl_orchestration} details the execution flow: upon activation, the orchestrator performs rapid feed-forward inferences to iteratively execute model-scaling actions until the estimated action value $Q_\theta(s_t, a_t) \le 0$ or no feasible actions exist, achieving stable closed-loop orchestration evolution.

%% file: 04_evaluation.tex
\section{Implementation}
\label{sec:implementation}

\begin{figure}[t]
\setlength{\abovecaptionskip}{3pt}
    \centering
    \includegraphics[width=\columnwidth]{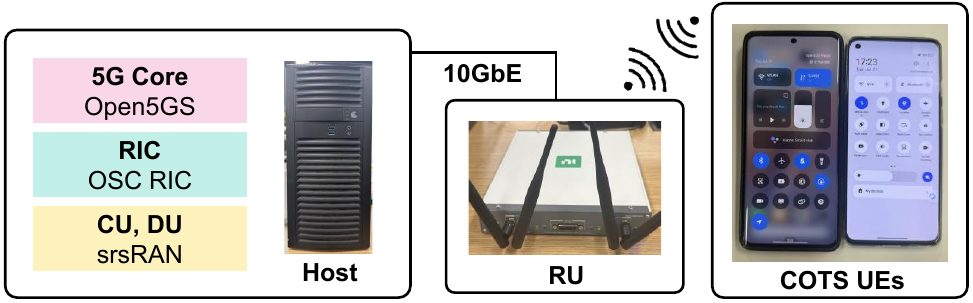}
    \caption{O-RAN testbed with COTS UEs and SDRs.}
    \label{fig:setup}
    \vspace{-5pt}
\end{figure}

We prototype \projectName on an end-to-end 5G O-RAN testbed built using the srsRAN \cite{srsRAN} stack with software-defined radios. As shown in Fig.~\ref{fig:setup}, the physical platform consists of a high-performance host machine running Ubuntu 22.04.1 LTS, powered by an Intel Xeon E5-2620 v4 CPU, \SI{32}{GB} RAM, and an NVIDIA GeForce GTX 1080 GPU (\SI{8}{GB} VRAM). The RF front-end is driven by a USRP X310 software-defined radio connected to commercial 5G User Equipments (UEs), including OnePlus 8T and Xiaomi 13 Pro smartphones configured via programmable sysmoISIM-SJA2 cards \cite{sysmoISIM}. The 5G Core Network (5GC) is instantiated locally using Open5GS \cite{open5gs}. To support fine-grained, near-real-time control loops, we deploy the OSC Near-RT RIC framework \cite{OSCRIC}, which manages E2 terminations and hosts active xApps on containerized Kubernetes infrastructure.

\projectName integrates its three core design modules across the O-RAN architecture without violating open interface standards. 
Within the Non-RT RIC, the Model Manager maintains the model catalog and offline variant repository, supplying pre-profiled variants to the Near-RT RIC prior to deployment. 
In the Near-RT RIC, the Runtime Monitor operates alongside active xApps to track operational telemetry. Since srsRAN does not expose all fine-grained execution metrics via standard key performance measurements (KPMs), we implemented custom hooks in the srsRAN stack and near-RT RIC service layers to extract per-xApp inference latencies, request frequencies, and aggregate GPU utilization without modifying standard E2 interfaces.
The Orchestration Agent is deployed in the Near-RT RIC as a controller module. Operating on a \SI{5}{s} monitoring window, it receives state vectors from the monitor and issues lightweight variant-switching commands directly to active xApps via local container configuration hooks.   

\section{Evaluation}
\label{sec:evaluation}

\noindent The key takeaways of our evaluations are:
\begin{itemize}[leftmargin = 0.3cm]
    \item \textbf{Drastic Latency Reduction:} Compared with static orchestration baseline, \projectName slashes the aggregate latency violation ratio from \SI{85.6}{\percent} to \SI{3.3}{\percent} and drops the average tail excess from \SI{81.9}{\percent} to \SI{5.1}{\percent} under operational dynamics (\S\ref{subsec:orchestration_effectiveness}).
    \item \textbf{Agile Runtime Adaptation:} \projectName rapidly responds to burst-induced resource contention and idle periods to adapt to varying operation conditions (\S\ref{subsec:runtime_adaptation}).
    \item \textbf{Negligible System Overhead:} The orchestration agent requires only \SI{0.23}{ms} per inference step without noticeable CPU, host memory, or GPU VRAM footprint (\S\ref{subsec:system_overhead}).
\end{itemize}

\subsection{Methodology}

We collected 14 native Key Performance Measurements (KPMs) exposed by srsRAN, covering radio and traffic measurements. We further added 47 custom hooks to collect finer-grained PHY/MAC and per-UE measurements. 

To evaluate \projectName across heterogeneous xApps, we developed six representative AI-driven xApps spanning different control timescales, training methods, and model architectures:
\begin{itemize}[leftmargin = 0.3cm]
    \item \textit{Traffic Prediction} \cite{habib2024transformer} employs a lightweight Transformer backbone to forecast short-term traffic loads over a sliding window of RAN KPMs.   
    \item \textit{Anomaly Detection} \cite{thill2021temporal} uses a Temporal Convolutional Autoencoder to identify multi-KPM network anomalies.
    \item \textit{QoE Prediction} \cite{ye2024dissecting} leverages an LSTM model to predict near-future QoE trajectories from temporal KPM streams.
    \item \textit{Energy Saver} \cite{wang2024energy} employs DQN-based control logic to select base station power-saving actions according to active radio traffic measurements.
    \item \textit{Jamming Detection} \cite{varotto2024detecting} uses a CNN backbone to classify physical-layer interference signatures from radio KPMs.
    \item \textit{Anomaly Localization} \cite{deng2021graph} utilizes a GNN to isolate topological anomaly sources from correlated KPM streams.
\end{itemize}
Across all workloads, xApp inference latencies are collected upon task completion, while host-level GPU and system metrics are sampled continuously at a \SI{10}{ms} granularity. 

\begin{figure}[t]
\setlength{\abovecaptionskip}{3pt}
    \centering
    \includegraphics[width=\columnwidth]{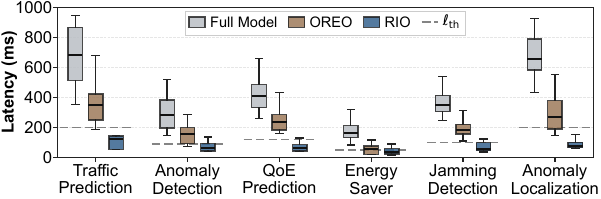}
    \caption{Latency distributions of xApp executions. 
    The dashed lines indicate the xApp-specific deadline requirements.}
    \label{fig:result_contrast}
    \vspace{-5pt}
\end{figure}

\noindent\textbf{Baseline.}
We benchmark \projectName against two representative baseline xApp deployment strategies:  
\begin{itemize}[leftmargin = 0.3cm]
    \item \textit{Full Model} is a basic deployment strategy in which every xApp runs the max-performance model variant. 
    \item \textit{OREO} \cite{mungari2024oreo} represents state-of-the-art O-RAN intelligence orchestration. Following an offline profiling and one-shot optimization methodology, OREO determines a fixed, static model-variant plan prior to deployment based on pre-profiled latency and resource metrics.  
\end{itemize}

\noindent\textbf{Metrics.}
We measure the xApp orchestration performance across three aspects:
\begin{itemize}[leftmargin = 0.3cm]
    \item \textit{Latency violation ratio} quantifies the aggregate frequency of deadline exceedances across active xApps. 
    \item \textit{Tail Excess} measures the severity of latency violations by quantifying the average relative overshoot over deadline.
    \item \textit{Normalized task performance} reflects the inference quality relative to the best performance.
\end{itemize}

\subsection{xApp Orchestration Effectiveness}
\label{subsec:orchestration_effectiveness}


To evaluate the effectiveness of \projectName in mitigating cross-xApp resource contention, we concurrently deploy all six representative xApps on the Near-RT RIC. 
All baselines are evaluated under identical physical hardware constraints, background traffic loads, and operational environments.

\begin{figure}[t]
\setlength{\abovecaptionskip}{3pt}
    \centering
    \includegraphics[width=\columnwidth]{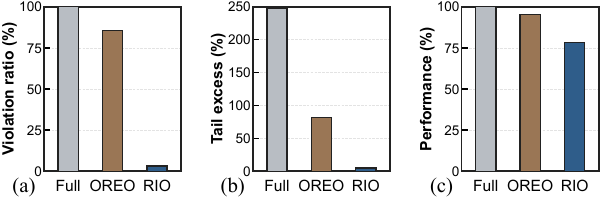}
    \caption{Quantitative metric comparison of 
    (a) latency violation ratio; (b) tail excess, and (c) normalized xApp performance.}
    \label{fig:result_metrics}
    \vspace{-5pt}
\end{figure}

\noindent\textbf{Results.}
Fig.~\ref{fig:result_contrast} shows the xApp latency distributions across the candidate schemes relative to their individual deadline thresholds ($l_{\text{th}}$).
We observe that deploying the full model results in severe resource contention, with median and tail latencies far exceeding their respective deadlines.
While OREO reduces median latencies by applying one-shot model selections offline, it fails to bound tail latencies under operational dynamics. 
A large portion of execution latency still consistently violates deadlines across all xApps.
The reason is that the static, pre-profiled xApp features cannot reflect runtime resource contention among coexisting xApps. The operational dynamic thus breaks the offline one-shot orchestration strategy.
In contrast, \projectName compresses the latency distributions for all six xApps by dynamically tracking runtime latency dynamics online.
Most executions are under tight deadline constraints.
Fig.~\ref{fig:result_metrics}(a,b) quantifies the violation ratio and average tail excess of baseline strategies. Compared with OREO, \projectName reduces the violation ratio from \SI{85.6}{\percent} to only \SI{3.3}{\percent} and the average tail excess from \SI{81.9}{\percent} to \SI{5.1}{\percent} without sacrificing too much task performance 
, retaining \SI{78.2}{\percent} vs. \SI{95.4}{\percent} for OREO.

\subsection{Runtime Adaptation}
\label{subsec:runtime_adaptation}

To evaluate the runtime adaptability of \projectName under varying operational conditions, we expose the system to two distinct runtime events: burst-induced resource contention and subsequent resource under-utilization.
The evaluation includes two critical events. (1) Contention Event ($E_1$): At $t = 10\text{ s}$, we place an external radio interference, frequently triggering the Anomaly Localization xApp with high query load (5 times/s). This sudden surge sharply increases GPU contention and the latency violation score; (2) Idle Event ($E_2$): At $t = 70\text{ s}$, after the system has stabilized from $E_1$, we remove the external radio interference, abruptly dropping the xApp workload demand and leaving the host GPU severely under-utilized.

\begin{figure}[t]
\setlength{\abovecaptionskip}{3pt}
    \centering
    \includegraphics[width=\columnwidth]{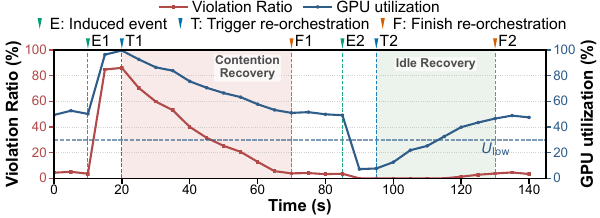}
    \caption{Event-triggered runtime adaptive orchestration in varying operational conditions.}
    \label{fig:result_robustness}
    \vspace{-5pt}
\end{figure}

\begin{figure}[t]
\setlength{\abovecaptionskip}{3pt}
    \centering
    \includegraphics[width=\columnwidth]{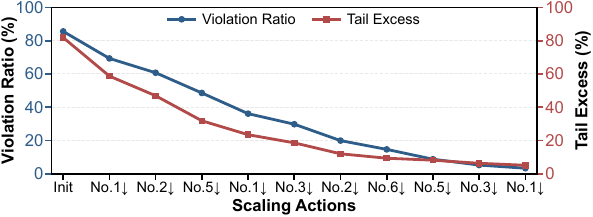}
    \caption{Step-wise orchestration process of \projectName. "No.$i\downarrow$" denotes down-scaling xApp $x_i$ by one level.}
    \label{fig:result_step}
    \vspace{-5pt}
\end{figure}

\noindent\textbf{Results.}
Fig.~\ref{fig:result_robustness} illustrates the latency violation ratio and GPU utilization across both controlled runtime events. Upon $E_1$, the burst query load saturates host compute resources, inducing immediate latency degradation across coexisting xApps. After persistent latency violations are observed, the Runtime Monitor freezes the state vector and triggers the initial re-orchestration episode at $t = 20\text{ s}$ ($T_1$). During the contention recovery phase, the Orchestration Agent evaluates state updates following each step-wise action and progressively down-scales active model variants. The detailed model scaling actions are shown in Fig.~\ref{fig:result_step}. By reducing computational and memory footprints, this targeted scaling systematically relieves cross-xApp resource contention, ultimately restoring host GPU utilization and latency violations to stable, compliant operating ranges with a near-zero violation ratio. Following $E_2$, the removal of the query burst causes GPU utilization to collapse below $10\%$, prompting the Runtime Monitor to initiate an idle recovery episode at $t = 95\text{ s}$ ($T_2$). Throughout the idle recovery phase, \projectName reclaims available hardware headroom by progressively up-scaling active model variants to higher-capacity alternatives. Consequently, GPU utilization is driven back to an optimal operating baseline, allowing the Near-RT RIC to maximize task accuracy across active xApps while strictly guaranteeing deadline compliance.

\subsection{System Overhead}
\label{subsec:system_overhead}

We further evaluate the computational and memory overhead introduced by \projectName. 
The main overhead comes from the Runtime Monitor and the Orchestration Agent. 
The Runtime Monitor collects lightweight telemetry, including standard E2 KPMs and per-xApp/system-level metrics via custom hooks. 
This monitoring procedure is integrated into the standard RIC execution workflow and imposes minimal additional overhead. 
The overhead of the Orchestration Agent arises from reinforcement learning policy inferences during variant selection. 
To rigorously quantify these footprints, we evaluate the average inference latency and resource consumption across 10,000 runs. Specifically, we measure the host CPU utilization, host memory, GPU utilization, and GPU memory (VRAM).

\noindent\textbf{Results.}
The DRL policy requires an average inference latency of only $\SI{0.23}{ms}$ per scaling decision. The overhead is negligible compared to the multi-millisecond processing latencies of active xApps. Consequently, \projectName operates without perturbing live control loops or disturbing normal xApp execution dynamics. 
System profiling further indicates that the overhead of \projectName on host CPU utilization, host memory usage, or GPU utilization is too little to be detected ($<$\SI{0.1}{\percent}). The GPU VRAM consumption is only \SI{3.12}{MB}.
These results show that \projectName provides continuous, closed-loop runtime orchestration while maintaining a negligible computational and memory footprint on the Near-RT RIC.

\subsection{Ablation Study}
\label{subsec:ablation}

\subsubsection{Impact of tail latency state encoding.}

To justify our choice of the percentile-based latency feature vector $l_i^{\text{tail}}(t)$ (Eq.~\ref{eq:state_latency} and Eq.~\ref{eq:latency_tail}), we evaluate policy performance across four candidate state representations with increasing dimensional complexity:
$S_1$ captures only the 95th-percentile latency ($p_{95}$); $S_2$ includes the 95th and 90th percentiles ($p_{95}+p_{90}$); $S_3$ captures the 95th, 90th, and 75th percentiles ($p_{95}+p_{90}+p_{75}$); and $S_4$ incorporates the median alongside upper percentiles ($p_{95}+p_{90}+p_{75}+p_{50}$). All four candidate encodings are evaluated using the identical Double DQN network architecture, training dataset, and orchestration parameters.  

\begin{figure}[t]
\setlength{\abovecaptionskip}{3pt}
    \centering
    \includegraphics[width=\columnwidth]{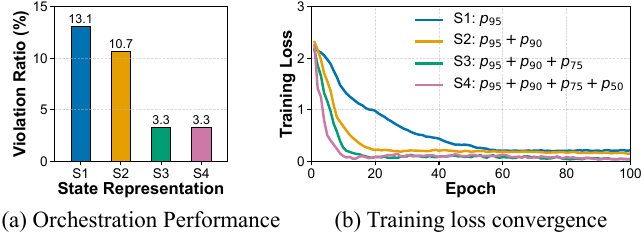}
    \caption{Impact of tail latency state encoding on orchestration performance:
    (a) post-orchestration latency violation ratio and 
    (b) training loss convergence.}
    \label{fig:ablation_loss}
    \vspace{-5pt}
\end{figure}

\noindent\textbf{Results.}
As shown in Fig.~\ref{fig:ablation_loss}(a), $S_1$ and $S_2$ yield high post-orchestration violation ratios of \SI{13.1}\percent and \SI{10.7}\percent, respectively. Furthermore, their training loss curves converge slowly to relatively high steady-state values (Fig.~\ref{fig:ablation_loss}(b)). This indicates that tracking only extreme upper-tail limits provides insufficient context for distribution variance shifts, leading the policy to select sub-optimal scaling actions.
Incorporating $p_{75}$ in $S_3$ enables the policy to observe broader distribution dynamics, accelerating training convergence and dropping the post-orchestration violation ratio to \SI{3.3}\percent.
Adding median latency ($p_{50}$) in $S_4$ yields no additional reduction in latency violations (\SI{3.3}\percent) and brings only a negligible improvement in training loss (\SI{0.044} vs. \SI{0.046}). Because median latencies offer little signal regarding transient tail contention, $S_4$ unnecessarily inflates the input state dimension without improving policy quality. Thus, we adopt $S_3 = [p_{95}, p_{90}, p_{75}]$ as the default tail-latency encoding, striking an optimal balance between distributional fidelity and minimal state dimension.


\subsubsection{Impact of RL backbone.}

We further evaluate the impact of the RL backbone on orchestration performance. We compare Double DQN with Vanilla DQN. Both agents use identical state representations, action spaces, offline transition datasets, and reward formulations. We compare the xApp latency distributions to evaluate the backbone effectiveness.

\noindent\textbf{Results.}
As illustrated in Fig.~\ref{fig:ablation_rl}, vanilla DQN produces an imbalanced, uncoordinated scaling configuration across co-located xApps. It over-penalizes high-complexity workloads like Traffic Prediction and Anomaly Localization by down-scaling them far beyond necessity, while leaving low-complexity workloads like Anomaly Detection and Energy Saver with persistent deadline violations. The reason is that vanilla DQN suffers from Q-value overestimation bias, leading to unstable policy choices. By decoupling greedy action selection from target Q-value evaluation, Double DQN eliminates overestimation bias. Double DQN achieves uniform latency compression across all deployed xApps, maintaining most execution latencies below target deadlines (see Fig.~\ref{fig:ablation_rl}). 



%% file: 06_related_work.tex
\section{Related Work}
\textbf{AI-driven xApps in O-RAN.}
Driven by the open architecture of O-RAN, AI-native RAN control and network optimization have gained substantial momentum in recent years \cite{azariah2024survey,elyasi2025ran,bonati2022openran,polese2022colo,tsampazi2024pandora,chu2023nnperf}.
A broad spectrum of AI/ML-driven xApps has been developed to automate diverse RAN management functions, including traffic prediction \cite{habib2024transformer}, traffic steering \cite{ntassah2023xapp,akman2024energy}, resource allocation and slicing \cite{bonati2022openran,polese2022colo}, QoE prediction \cite{agarwal2022qoe,ye2024dissecting}, energy saving \cite{wang2024energy}, anomaly detection \cite{thill2021temporal,sapavath2023experimental,rahman2025sajd,zumegen2024beamarmor}, jamming detection \cite{varotto2024detecting}, and anomaly localization \cite{deng2021graph}. 
These works demonstrate the growing role of AI/ML models as core building blocks of xApps, but they mainly focus on the design and optimization of individual xApp functions. In contrast, \projectName focuses on the runtime coexistence of multiple AI/ML-based xApps, where cross-xApp resource contention and latency dynamics must be jointly optimized online.

\textbf{O-RAN resource management.}
Efficiently managing heterogeneous computing workloads poses a central operational challenge in O-RAN architectures.
Existing literature, such as \textit{Concordia} \cite{foukas2021concordia}, \textit{ECORAN} \cite{ayala2024mean}, and \textit{CORMO-RAN} \cite{calagna2025cormo}. investigates shared computing frameworks tailored for virtualized RAN functions.
\textit{CloudRIC} \cite{schiavo2024cloudric}, enables multiple DUs to share a pool of heterogeneous computing resources.
\textit{YinYangRAN} \cite{schiavo2024yinyangran} introduces GPU multiplexing strategies that balance RAN processing with concurrent AI application demands to preserve system reliability.
\textit{ScalO-RAN} \cite{maxenti2024scalo} further allocates AI-based O-RAN applications across computing nodes while accounting for application-specific latency requirements and infrastructure energy consumption.
\textit{FlexScale} \cite{kumar2025flexscale} scales Near-RT RIC instances and distributes xApp workloads according to runtime CPU utilization and latency.
Simultaneously, research from both academia \cite{kholmatov2025aora} and industry \cite{ananthanarayanan2025distributed} has focused on integrating external edge computing tasks, \eg, MEC video analytics \cite{yi2025towards}, directly into the RAN to minimize end-to-end latency.
Unlike these efforts, \projectName mainly focuses on system contention introduced by coexistence of multiple xApps and addresses the unique challenge of managing concurrent execution of AI-driven xApps in O-RAN.



\begin{figure}[t]
\setlength{\abovecaptionskip}{3pt}
    \centering
    \includegraphics[width=0.47\textwidth]{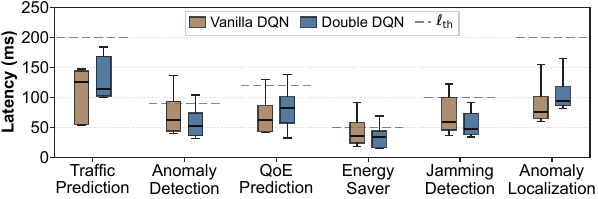}
    \caption{Latency distributions of xApp execution under different RL backbones. The dashed lines indicate the xApp-specific deadline requirements.}
    \label{fig:ablation_rl}
    \vspace{-5pt}
\end{figure}

\textbf{O-RAN intelligence orchestration.}
Our work is closely related to the RAN intelligence orchestration frameworks. Prior works have proposed orchestration frameworks for the coordinated management of coexisting xApps. For example, \textit{OrchestRAN} \cite{d2022orchestran} formalizes the selection and placement of AI applications as an orchestration problem, modeling each application as a static service with an isolated, pre-profiled performance profile. To improve efficiency, \textit{OREO} \cite{mungari2024oreo} introduces a finer granularity by decomposing AI services into reusable functions to enable cross-xApp function sharing. It further formulates resource allocation as an NP-hard optimization problem and develops an algorithmic solution that closely approximates the optimum.
However, these approaches implicitly assume that xApp execution profiles remain stable and predictable post-deployment.
In contrast, our empirical measurements reveal that xApp execution behavior is inherently dynamic and highly sensitive to cross-xApp resource contention and fluctuating query loads.
To bridge this critical gap, \projectName shifts the paradigm from rigid, one-shot offline orchestration to runtime-aware, continuous orchestration for live O-RAN operations.


%% file: 07_conclusion.tex
\section{Conclusion}
This paper introduces \projectName, a novel runtime-aware intelligence orchestration framework designed for harmonious xApp coexistence in O-RAN. By moving beyond rigid offline profiling and one-shot pre-deployment decisions, \projectName dynamically tracks online execution latencies, cross-xApp resource contention, and system utilization without disturbing live RAN workflows. Driven by an orchestration agent, \projectName continuously adapts active model-variant selection on the fly, enabling closed-loop, step-wise orchestration evolution. Extensive evaluations on a realistic 5G O-RAN testbed demonstrate the advantages of \projectName in properly managing xApps and reducing deadline violations. We believe \projectName can potentially facilitate xApp coexistence for NextG AI-native cellular networks.